\documentclass[11pt,letterpaper]{article}

\usepackage[T1]{fontenc}

\usepackage{lmodern}
\usepackage[margin=1.06in]{geometry}
\usepackage{amsmath,amssymb,amsthm}
\usepackage{booktabs}
\usepackage{array}
\usepackage{enumitem}
\usepackage{microtype}
\usepackage{tikz}
\usepackage[colorlinks=true,linkcolor=blue!55!black,citecolor=blue!55!black,urlcolor=blue!55!black]{hyperref}

\theoremstyle{plain}
\newtheorem{theorem}{Theorem}[section]
\newtheorem{proposition}[theorem]{Proposition}
\newtheorem{lemma}[theorem]{Lemma}
\newtheorem{corollary}[theorem]{Corollary}

\theoremstyle{definition}

\newcommand{\E}{\mathbb{E}}
\newcommand{\PP}{\mathbb{P}}
\newcommand{\R}{\mathbb{R}}
\newcommand{\one}{\mathbf{1}}

\hypersetup{pdftitle={Four Candidates Suffice in Small Electorates: Condorcet Winning Sets with Few Rankings or Few Voters},
 pdfauthor={Daniel Karabekyan and Alexander Karpov},
 pdfsubject={Condorcet winning sets with few distinct rankings or few voters}}
\setlist{itemsep=2pt,topsep=4pt}
\title{Four Candidates Suffice in Small Electorates\\[3pt]
\large Condorcet Winning Sets with Few Rankings or Few Voters}
\author{Daniel Karabekyan\qquad Alexander Karpov\\[4pt]
\normalsize HSE University, Moscow, Russia}
\date{December 2026}

\begin{document}
\maketitle
\begin{abstract}
For every election with at most 104 equally weighted voters, there is a
committee of at most four candidates such that no strict majority prefers
any one outsider to all its members. The number of candidates is unrestricted.
The guarantee extends to every even electorate through 118 voters.
If a tie counts as a defeat, four candidates suffice for every electorate
through 85 voters and every odd electorate through 103 voters. For arbitrary
positive weights on at most 31 distinct rankings, some committee of at most
four faces opposition below $0.499998$ from every outsider. We repeatedly
reduce the support of a lottery over candidates. For equal weights we use
integer intersection sizes and a trace inequality for incidence matrices.
Exact rational certificates verify the finite inequalities in the proof.
\end{abstract}

\section{How many voters would it take to need five seats?}

A panel must name a shortlist. For each excluded candidate, a majority of
the panel should prefer someone on the list to that candidate. Two panelists
may defend the same list for entirely different reasons. An objection succeeds
only if enough panelists agree on a single outsider and each ranks that
outsider above the entire list. A shortlist that withstands all such
objections is a Condorcet winning set in the sense of
Elkind, Lang and Saffidine~\cite{ELS11,ELS15}.

The size of the smallest winning set is the \emph{Condorcet dimension}.
Charikar et al.~\cite{CLRVW25} proved that six candidates always suffice.
Nguyen, Song and Lin~\cite{NSL25} reduced the bound to five.
A recent construction~\cite{Hex2611a} gives a finite election in which
every triple faces opposition strictly above one half. This leaves two
possibilities for the maximum dimension, four and five. How many voters would be needed to defeat every quartet, and how many different rankings would they have to submit?

The two counts lead to different proofs. Replicating every ballot can
make the electorate arbitrarily large without changing the number of
rankings. Conversely, if all ballots are different, their equal weights
still force every coalition to have an integer number of members. Both
restrictions help even when the candidate set is arbitrarily large.

\subsection{Definitions and results}
Let $C$ be a nonempty finite set of candidates. Each voter $v$ in a finite electorate has a strict
linear order $\succ_v$ of $C$ and weight $\omega_v>0$, with $\sum_v\omega_v=1$.
Write $M$ for the number of distinct orders. With $n$ equally weighted voters
each weight is $1/n$. For a nonempty committee $S\subseteq C$, define
\[
 q(y,S)=\sum_{v:\ y\succ_v s\ \text{for all }s\in S}\omega_v,
 \qquad Q(S)=\max_{y\in C\setminus S}q(y,S),
\]
where $Q(C)=0$. We call $S$ \emph{strictly winning} if $Q(S)<1/2$ and
\emph{weakly winning} if $Q(S)\le1/2$. We use the strict convention for
Condorcet dimension unless specified otherwise. The two conventions agree
for odd $n$ with equal weights. Enlarging $S$ cannot increase $Q(S)$.
If $|C|\le4$, the whole set works, so assume $|C|\ge5$ below.

\begin{theorem}[Weighted rankings]\label{thm:rankings}
For arbitrary positive voter weights there is a committee $S$ of at most
four candidates with
\begin{enumerate}[label=(\alph*)]
\item $Q(S)<0.499450$ if $M\le30$,
\item $Q(S)<0.499998$ if $M\le31$.
\end{enumerate}
\end{theorem}
The first bound follows from an explicit product. The second uses a
finite rational verification of an inequality for the last two choices.

\begin{theorem}[Equal weights]\label{thm:voters}
Every election with $n$ equally weighted voters admits a committee of at
most four with the guarantees below.
\end{theorem}
\begin{center}
\begin{tabular}{@{}lll@{}}
\toprule
Voters & Sizes covered & Maximum opposition \\
\midrule
Odd & $n\le103$ & $Q(S)<1/2$ \\
Even & $n\le84$ & $Q(S)<1/2$ \\
Even & $n\le118$ & $Q(S)\le1/2$ \\
\bottomrule
\end{tabular}
\end{center}
For $n=1$ the voter's top choice wins. Together the rows give weak
winning for every $n\le104$ and strict winning for every $n\le85$.
The first sizes left open are 105 for odd electorates,
86 for strict winning at even sizes and 120 for weak winning at even
sizes. Each guarantee is an existence result. None asserts sharpness.

\subsection{Relation to previous bounds}
Elkind et al.~\cite{ELS15} observe that the top choices of
$\lfloor n/2\rfloor+1$ voters suffice for a strict win. With four seats
the same idea works for weighted rankings. Combine identical ballots
and take the top choices of the four heaviest rankings, or of all
rankings if there are fewer. Their combined weight is at least
$\min\{1,4/M\}$, and none of these voters can support an outsider.
This gives strict winning for $M\le7$ and weak winning for $M\le8$.
For equal voters the same guarantees hold through seven and eight voters,
respectively. Our strict guarantees extend the weighted range from 7 to 31
rankings and the odd range from 7 to 103 voters, more than fourfold
and fourteenfold, respectively.

There is a complementary restriction on the number of candidates.
Orient every pair by majority, breaking ties arbitrarily. If every quartet
faces a \emph{strict} majority for an outsider, that outsider beats each
of the four in this tournament. Thus its domination number is at least
five, requiring at least 48 vertices by Reid et al.~\cite[Corollary~7]{Reid04}.
Our companion paper~\cite{KK} applies this observation to preference
domains for odd electorates. Here it applies to failure of weak winning
for either parity. It need not apply to a defeat by exactly half the voters.
An odd equal-weight counterexample therefore needs at least 48
candidates, 32 distinct rankings and 105 voters.

Other parameter choices lead to different bounds. A recent certificate
gives a strict four-member guarantee through 28 candidates for all voter
counts~\cite{AFTD28}. For triples, see the computational work of
Zilberstein et al.~\cite{ZMB26} and the eleven-candidate certificate
of Portnaia-Sharp~\cite{PS26}. Geometric restrictions on preferences
also give small winning sets~\cite{LVvS26,dAH26}.
For the unrestricted problem, let
$A_4=\sup_E\min_{1\le |S|\le4}Q_E(S)$, where $E$ ranges over finite
equal-weight elections. A collaborative announcement~\cite{Shah26}
reports $A_4>0.4978434$. The report \emph{Committee opposition}~\cite{Morete26}
gives a computational lower bound above $0.4982029$. Neither number
gives a lower bound for small electorates.

\subsection{Proof idea}
The five-candidate argument~\cite{NSL25,CRW26} places a pivot on each
ballot. For any outsider, the weight of ballots ranking it above their
pivot is at most $1-t$. To bound the rest of its opposition, it suffices
to count ballots on which the entire committee lies below the pivot.
A lottery puts mass at most $t$ below each pivot. Four independent draws
would give $1-t+t^4$, whose minimum exceeds one half.

We instead discard a ballot as soon as a chosen candidate reaches its
pivot. We can then replace the lottery by one with at most as many
candidates as there are remaining rankings. Removing the chosen candidate
reduces the probability of missing a surviving ballot on the next draw.
Repeating both steps gives Theorem~\ref{thm:rankings}.
For equal voters we count the ballots that survive all four choices.
A counterexample would give a family of sets with large fourfold
intersections. Restricting this family to one of its sets lets us apply
the same argument with fewer choices. For two of the remaining cases,
101 and 116 voters, we use the voters outside that set as well. They
limit the overlaps inside it, giving a bound on the sum of squared
entries of a weighted Gram matrix. Sections~\ref{sec:equal}--\ref{sec:trace}
carry out this reduction. Appendix~\ref{sec:barrier} describes precisely
which relaxations lose information in large electorates.

\section{A balanced cut and a sparse lottery}\label{sec:cut}
Let $V$ be a finite set of distinct strict linear rankings over a finite candidate set $C$ of size $d$, with positive weights $\omega_v > 0$ summing to $1$. We write $\PP_v(\cdot)$ for probability with respect to $\omega$.

\begin{lemma}[Balanced quantile cut, adapted from~\cite{NSL25,CRW26}]\label{lem:cut}
For every $t \in (0, 1)$, there exist a probability distribution $p = (p_y)_{y \in C}$ on $C$ and, for each ranking $v \in V$, a pivot candidate $c_v \in C$ such that, letting $L_v = \{y \in C : c_v \succ_v y\}$ be the set of candidates ranked strictly below $c_v$ on ballot $v$,
\begin{align}
    p(L_v) &\;\le\; t && \text{for every } v \in V, \label{eq:cut-low} \\
    \PP_v(y \succ_v c_v) &\;\le\; 1 - t && \text{for every } y \in C, \label{eq:cut-above} \\
    \PP_v(y \in L_v) &\;\le\; t && \text{for every } y \in C \text{ with } p_y > 0. \label{eq:cut-support}
\end{align}
\end{lemma}

We include a short self-contained proof to keep track of candidates with zero limiting mass, which is needed for~\eqref{eq:cut-above}--\eqref{eq:cut-support}.

\begin{proof}
For any strictly positive distribution $p \in \Delta(C)$ and each ballot $v \in V$, partition $[0, 1]$ into contiguous intervals (bins) of lengths $p_y$ ordered from the worst-ranked candidate at $0$ to the best-ranked candidate at $1$. Define the score $h_y(p)$ of candidate $y$ to be the $\omega$-weighted average over $v \in V$ of the fraction of $y$'s bin that lies above $t$. Then $h_y$ is continuous on the interior of $\Delta(C)$, and summing the total length above $t$ on each ballot gives $\sum_{y \in C} p_y h_y(p) = 1 - t$.

Fix an integer $b \ge 1$ and consider the continuous self-map $\Phi_b$ on the compact convex subset $\Delta_b = \{p \in \Delta(C) : p_y \ge e^{-b}/d \text{ for all } y \in C\}$ defined by
\[
    (\Phi_b(p))_y \;=\; \frac{\exp(b\, h_y(p))}{\sum_{z \in C} \exp(b\, h_z(p))}.
\]
Since $h_y \in [0, 1]$, every coordinate satisfies $(\Phi_b(p))_y \ge e^{-b}/d$, so Brouwer's fixed-point theorem yields a fixed point $p^{(b)} \in \Delta_b$. For each ballot $v$, select a pivot $c_v^{(b)} \in C$ whose closed bin contains $t$ (choosing arbitrarily at a boundary).

Because $C$ and $V$ are finite, we may pass to a subsequence as $b \to \infty$ along which $p^{(b)} \to p \in \Delta(C)$, the scores $h_y(p^{(b)}) \to h_y^*$ converge, and every pivot $c_v^{(b)} = c_v$ stabilizes. If $h_y^* < \max_{z \in C} h_z^*$, then the fixed-point equation forces $p_y^{(b)} \to 0$. Hence every candidate with $p_y > 0$ achieves $h_y^* = \max_z h_z^*$. Since $\sum_y p_y h_y^* = 1 - t$, this maximum equals $1 - t$, so $h_y^* \le 1 - t$ for all $y \in C$ and $h_y^* = 1 - t$ whenever $p_y > 0$.

For each $v$, the bin of $c_v$ contains $t$ along the subsequence, so $p^{(b)}(L_v) \le t$, yielding~\eqref{eq:cut-low} in the limit. Moreover, any candidate $y \succ_v c_v$ has its entire bin above $t$ along the subsequence (contributing $1$ to $h_y(p^{(b)})$), and any $y \in L_v$ has its entire bin below $t$ (contributing $0$). Therefore
\[
    \PP_v(y \succ_v c_v) \;\le\; h_y^* \;\le\; 1 - t \qquad (\forall y \in C),
\]
giving~\eqref{eq:cut-above}, while for $p_y > 0$ we have $1 - \PP_v(y \in L_v) = \PP_v(y \succeq_v c_v) \ge h_y^* = 1 - t$, giving~\eqref{eq:cut-support}.
\end{proof}

\begin{corollary}[Opposition bound]\label{cor:cut-reduction}
In the setting of Lemma~\ref{lem:cut}, define $W(S) = \PP_v(S \subseteq L_v)$ for any committee $S \subseteq C$. Then
\begin{equation}\label{eq:cut-bound}
    Q(S) \;\le\; 1 - t + W(S).
\end{equation}
\end{corollary}

\begin{proof}
For any challenger $y \notin S$ and any ballot $v$, if $y$ is ranked above every member of $S$ then either $y \succ_v c_v$ or $c_v \succeq_v y \succ_v s$ for all $s \in S$, which implies $S \subseteq L_v$. By~\eqref{eq:cut-above}, $q(y, S) \le \PP_v(y \succ_v c_v) + \PP_v(S \subseteq L_v) \le 1 - t + W(S)$.
\end{proof}

A ranking \emph{survives} if all choices so far lie in its low set.
Equivalently, we seek to hit the sets $C\setminus L_v$. We use the following lemma
also for arbitrary incidence matrices, with one coordinate per constraint.
\begin{lemma}[Support compression]\label{lem:compress}
Suppose $m \ge 1$ rankings remain uncovered, and $p$ is a probability distribution on a set of available candidates such that $p(L_v) \le x < 1$ for every remaining ranking $v$. Then there exists a probability distribution $\tilde{p}$ supported on at most $m$ candidates in $\operatorname{supp}(p)$ such that $\tilde{p}(L_v) \le x$ for every remaining ranking $v$.
\end{lemma}

\begin{proof}
For each candidate $y \in \operatorname{supp}(p)$, let $a^{(y)} \in \{0, 1\}^m$ be its membership indicator vector across the $m$ remaining low sets $L_v$. Let $K = \operatorname{conv}\{a^{(y)} : y \in \operatorname{supp}(p)\} \subseteq \R^m$. The vector $z = \sum_y p_y a^{(y)}$ lies in $K$ and satisfies $z \le x \one$ coordinatewise. Minimize $\sum_{v=1}^m u_v$ over the compact set $\{u \in K : u \le x\one\}$, and let $u^*$ be a minimizer.

If $\dim(K) \le m - 1$, Carath\'eodory's theorem represents $u^*$ as a convex combination of at most $m$ vertices $a^{(y)}$. If $\dim(K) = m$, then $u^*$ cannot lie in the interior of $K$ (otherwise $u^* - \varepsilon \one \in K$ for small $\varepsilon > 0$ would strictly decrease the coordinate sum while preserving $u \le x\one$). Hence $u^*$ lies on a proper face of $K$ of dimension at most $m - 1$, and Carath\'eodory's theorem again writes $u^*$ as a convex combination of at most $m$ vertices $a^{(y)}$. The convex weights define $\tilde{p}$.
\end{proof}

\section{Four choices with few distinct rankings}\label{sec:30}
\subsection{A product bound}
\paragraph{Renormalization after one draw.}
Suppose $m$ rankings remain, with low-set cap $x < 1$. Compress the lottery by Lemma~\ref{lem:compress} to at most $m$ candidates, and draw a candidate $c$ according to $\tilde{p}$ (with mass $p = \tilde{p}_c$). Keep only the rankings $v$ on which $c \in L_v$. On every other ranking, $c$ lies at or above the pivot, so we can discard that ranking. If $p = 1$, no ranking can have $c \in L_v$ (since $x < 1$), so $W = 0$ immediately. Otherwise, remove $c$ from the lottery and renormalize by setting $\tilde{p}'_y = \tilde{p}_y / (1 - p)$ for $y \ne c$. On every surviving ranking $v$, since $c \in L_v$,
\begin{equation}\label{eq:renorm}
    \tilde{p}'(L_v \setminus \{c\}) \;=\; \frac{\tilde{p}(L_v) - p}{1 - p} \;\le\; \frac{x - p}{1 - p} \;=:\; x'.
\end{equation}
If $p \ge x$, then $x' \le 0$ and the next draw covers all surviving rankings with certainty. Moreover, if only $m' = 1$ ranking survives, choosing any candidate outside $L_v$ (which exists since $x' < 1$) covers it immediately.
\begin{proof}[Proof of Theorem~\ref{thm:rankings}(a) ($M \le 30$)]
Use $M=30$ as an upper bound on the number of rankings and take $t=19/30$. Apply Lemma~\ref{lem:cut} at threshold $t$ to obtain the initial lottery $p$ and low sets $L_v$.

Consider the randomized four-step procedure that, at each step $j \in \{0, 1, 2, 3\}$, compresses the current lottery on the $m_j$ surviving rankings via Lemma~\ref{lem:compress}, draws one candidate $c_{j+1}$ with mass $p^{(j)}$, retains only the rankings where $c_{j+1} \in L_v$, and, for $j<3$, updates the cap by $x_{j+1} = (x_j - p^{(j)})/(1 - p^{(j)})$. Let $W_j$ be the surviving voter weight after $j$ draws (so $W_0 = 1$, $x_0 = t$, $m_0 \le M$).

If any realization of this decision tree yields $W_4 = 0$ (or reaches $m_j \le 1$ or $x_j \le 0$ for some $j \le 3$), then completing that branch to a $4$-member committee gives $W(S) = 0$ and $Q(S) \le 1 - t = 11/30 < 1/2$. Otherwise, every branch satisfies $m_j \ge 2$ and $x_j > 0$ for $j = 0, 1, 2, 3$, and $W_4 > 0$.

Write $\mathcal F_j$ for the history after $j$ draws. The following bounds hold conditionally on this history.
\begin{enumerate}[label=(\roman*),leftmargin=2em]
    \item Every surviving ranking stays uncovered with probability $\tilde{p}(L_v) \le x_j$, so $\E[m_{j+1} \mid \mathcal{F}_j] \le x_j m_j \le t m_j$ (since the caps are nonincreasing), hence $\E[m_j] \le M t^j$, and $\E[W_{j+1}/W_j \mid \mathcal{F}_j] \le x_j$.
    \item Because $\tilde{p}$ is supported on at most $m_j$ candidates, Cauchy--Schwarz gives $\E[p^{(j)} \mid \mathcal{F}_j] = \sum_y \tilde{p}_y^2 \ge 1/m_j$.
    \item For $j\le 2$, by~\eqref{eq:renorm}, $1 - x_{j+1} = (1 - x_j)/(1 - p^{(j)})$. Since $-\log(1 - p)$ is convex and increasing on $[0, 1)$, Jensen's inequality gives
    \[
        \E[\log(1 - x_{j+1}) - \log(1 - x_j) \mid \mathcal{F}_j]
        \;=\; \E[-\log(1 - p^{(j)}) \mid \mathcal{F}_j]
        \;\ge\; -\log\!\left(1 - \frac{1}{m_j}\right)
        \;=\; \log\frac{m_j}{m_j - 1}.
    \]
\end{enumerate}
Because $u \mapsto \log(u/(u-1))$ is convex and decreasing for $u > 1$, applying Jensen's inequality again with $\E[m_j] \le M t^j$ yields
\[
    \E[\log(1 - x_{j+1})] - \E[\log(1 - x_j)] \;\ge\; \log\frac{M t^j}{M t^j - 1}
    \qquad (j = 0, 1, 2).
\]
Define $z_0 = 1 - t$ and $z_{j+1} = z_j / (1 - 1/(M t^j))$ for $j = 0, 1, 2$. Summing the telescoping bound gives $\E[\log(1 - x_j)] \ge \log z_j$, and since $\log$ is concave, $\E[1 - x_j] \ge z_j$, i.e., $\E[x_j] \le 1 - z_j$. Finally, applying Jensen's inequality to $\log(W_{j+1}/W_j)$ and then to $\log x_j$,
\[
    \E[\log W_4] \;=\; \sum_{j=0}^3 \E\!\left[\log\frac{W_{j+1}}{W_j}\right]
    \;\le\; \sum_{j=0}^3 \E[\log x_j]
    \;\le\; \sum_{j=0}^3 \log(1 - z_j).
\]
Hence at least one $4$-candidate sequence $S$ achieves $W(S) \le \prod_{j=0}^3 (1 - z_j)$. Evaluating this exact rational product at $M = 30$, $t = 19/30$ gives
\begin{align*}
    z_0 &= \frac{11}{30}, &
    z_1 &= \frac{11}{29}, &
    z_2 &= \frac{11 \cdot 19}{29 \cdot 18} = \frac{209}{522}, &
    z_3 &= \frac{209 \cdot 361}{522 \cdot 331} = \frac{75449}{172782},
\end{align*}
and therefore, by Corollary~\ref{cor:cut-reduction},
\[
    Q(S) \;\le\; \frac{11}{30} + \prod_{j=0}^3 (1 - z_j)
    \;=\; \frac{2177245633}{4359289860}
    \;\approx\; 0.4994496 \;<\; \frac{1}{2}. \qedhere
\]
\end{proof}

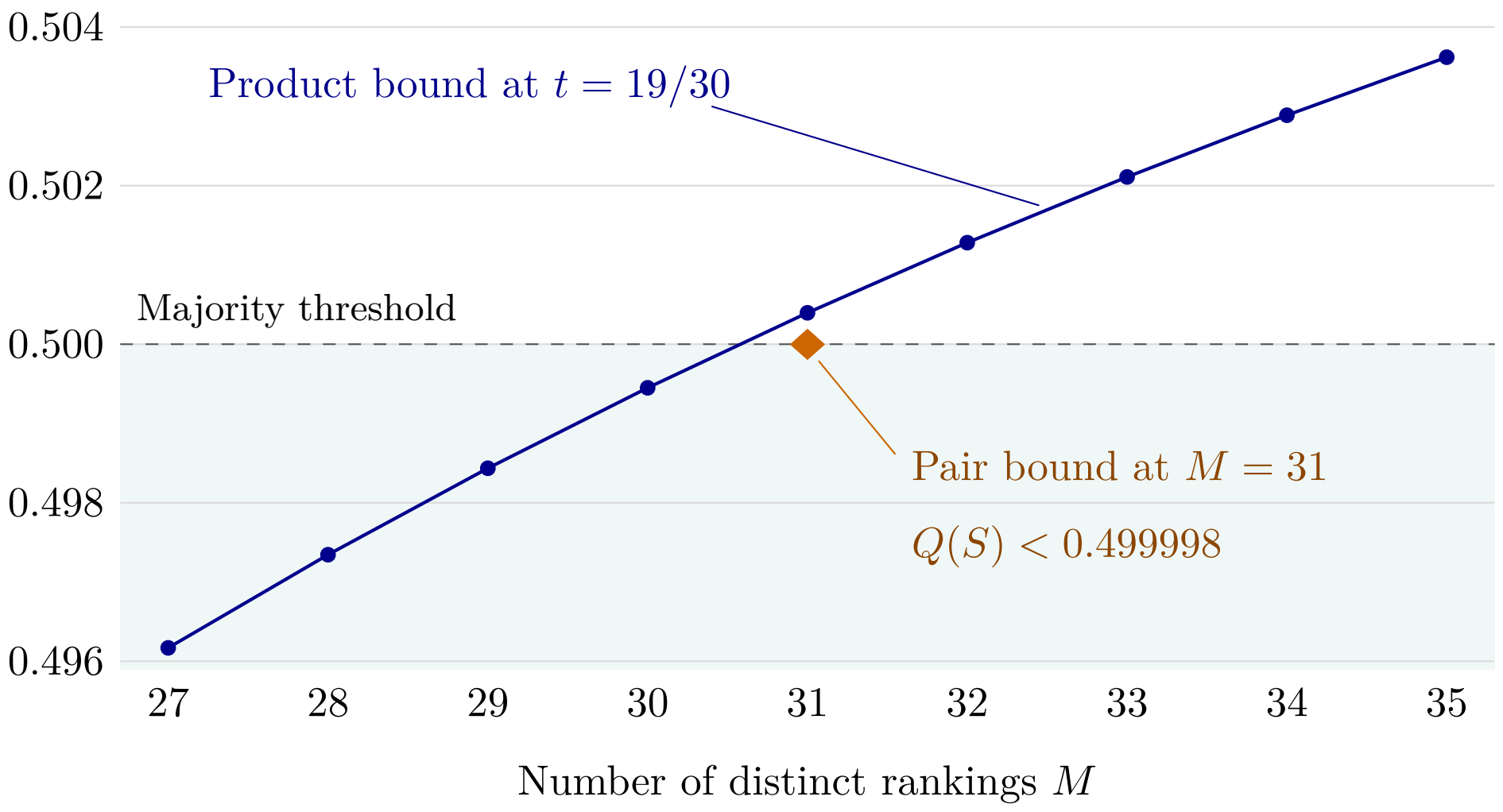
\begin{figure}[ht]
\centering
\begin{tikzpicture}[x=1.33cm,y=.66cm,font=\small]
\fill[teal!6] (-.3,-4.1) rectangle (8.3,0);
\foreach \yy/\labelval in {-4/0.496,-2/0.498,0/0.500,2/0.502,4/0.504}{
 \draw[gray!28] (-.3,\yy) -- (8.3,\yy);
 \node[left] at (-.3,\yy) {\labelval};
}
\foreach \xx in {0,...,8}{
 \node[below] at (\xx,-4.15) {\the\numexpr\xx+27\relax};
}
\draw[black!65,dashed] (-.3,0) -- (8.3,0);
\node[anchor=south west] at (-.3,0) {\footnotesize Majority threshold};
\draw[blue!55!black,thick] plot[mark=*,mark size=1.45pt] coordinates {(0,-3.830509) (1,-2.655373) (2,-1.564942) (3,-0.550387) (4,0.395935) (5,1.280677) (6,2.109653) (7,2.887970) (8,3.620130)};
\node[blue!55!black,anchor=west] at (.15,3.25) {Product bound at $t=19/30$};
\draw[blue!55!black,thin] (3.4,3) -- (5.45,1.75);
\fill[orange!80!black] (3.89,-.002376) -- (4,-.2) -- (4.11,-.002376) -- (4,.196) -- cycle;
\draw[orange!80!black] (4.07,-.21) -- (4.55,-1.39);
\node[anchor=west,orange!55!black] at (4.55,-1.53) {Pair bound at $M=31$};
\node[anchor=west,orange!55!black] at (4.55,-2.55) {$Q(S)<0.499998$};
\node at (4,-5.55) {Number of distinct rankings $M$};
\end{tikzpicture}
\caption{Upper bounds on maximum opposition. The product first exceeds
one half at 31 rankings in the range shown. The diamond lies just below
one half, a difference too small to resolve at this scale.}
\label{fig:rankings}
\end{figure}
The same derivation with $M$ in place of 30 gives the product in
Figure~\ref{fig:rankings}. The estimate $\E m_j\le Mt^j$ is an average
over branches. Individual branches can retain more rankings.

\subsection{Using integer counts in the last two choices}\label{sec:31}
At $M=31$ the product in Figure~\ref{fig:rankings} exceeds one half.
For the last two choices we can exploit one quantity that is always
integral, the number of positions below the pivot on each ballot.

Fix $t = 3159/5000 = 0.6318$ and define the affine function
\[
    H(m, x) \;=\; A - B m - C x,
    \qquad A = 9.68351,\quad B = 0.0172667,\quad C = 10.857365
\]
with exact decimal coefficients. For $2 \le m \le 31$ and $0 \le x \le t$, one checks directly that $H(m, x) \ge H(31, t) > 2.28 > 0$.

\begin{lemma}[Two-choice pair bound]\label{lem:pair}
Suppose $2 \le m \le 31$ rankings remain (with weights normalized to $1$) and a lottery satisfies $p(L_v) \le x \le t$ on every remaining ranking. Then there exists a pair of candidates (possibly repeated, which can be padded to distinct candidates) leaving total uncovered weight at most $1 / H(m, x)$.
\end{lemma}

\begin{proof}
Compress the lottery via Lemma~\ref{lem:compress} to at most $m$ candidates, and pad to $m$ positions with zero-mass duplicates if needed. Write $c_{ij}$ for the weight on which both positions $i,j$ are low. We derive necessary inequalities under the assumption $c_{ij}\ge b>0$ for all pairs, including repetitions. Let $p_i$ be the lottery masses, $w_i = \PP_v(i \in L_v)$, and on a random ranking $v$ identify $L_v$ with its low positions and let $z = \sum_{i \in L_v} p_i$ be the low mass and $h = |L_v|$ be the number of low positions. Then $z \le x$ everywhere and, averaging $c_{ij} \ge b$ over $j$ with weights $p_j$,
\[
    x w_i \;\ge\; \E[z\,\one_{\{i \in L_v\}}]
    \;=\; p_i w_i + \sum_{j \ne i} p_j c_{ij}
    \;\ge\; p_i w_i + (1 - p_i) b.
\]
If $p_i = 1$, then $w_i = 0$ (since $x < 1$), contradicting $c_{ii} = w_i \ge b > 0$. Hence $p_i < x$ for all $i$ and
\begin{equation}\label{eq:wi-lower}
    w_i \;\ge\; \frac{b(1 - p_i)}{x - p_i}.
\end{equation}
The following four tests rule out combinations of $x$ and $b$.

\smallskip
\noindent\emph{Exclusion 1 ($mx \le 1$).} Since $p_i < x$ for all $i = 1, \dots, m$, summing gives $1 < mx$.

\smallskip
\noindent\emph{Exclusion 2 (Second-moment variance bound).} Let $e = 1/m$, $V = \sum_{i=1}^m (p_i - e)^2$, and set
\[
    D \;=\; x^2 - b\!\left(1 + \frac{1 - x}{mx - 1}\right),
    \qquad
    L \;=\; \frac{x b (1 - x)}{(x - e)^2}.
\]
Expanding $\E[z^2] - b \le x^2 - b$ gives
\[
    x^2 - b \;\ge\; \sum_{i=1}^m p_i^2 (w_i - b) + \sum_{i \ne j} p_i p_j (c_{ij} - b).
\]
By~\eqref{eq:wi-lower}, $w_i - b \ge b(1 - x)/(x - p_i)$. Using the exact algebraic identity (since $\sum_i (p_i - e) = 0$)
\[
    \sum_{i=1}^m \frac{p_i^2}{x - p_i} - \frac{1}{mx - 1}
    \;=\; \frac{x^2}{(x - e)^2} \sum_{i=1}^m \frac{(p_i - e)^2}{x - p_i}
    \;\ge\; \frac{x V}{(x - e)^2},
\]
we obtain the master inequality
\begin{equation}\label{eq:master-pair}
    D \;\ge\; L V + \sum_{i \ne j} p_i p_j (c_{ij} - b).
\end{equation}
In particular, $D < 0$ is impossible.

\smallskip
\noindent\emph{Exclusion 3 (Heavy-ballot split).} Let $k = \lfloor mx \rfloor$. If $b m(m - 1) > k(k - 1)$, then $\E[h(h-1)] = \sum_{i \ne j} c_{ij} \ge b m(m - 1) > k(k - 1)$, so some ranking must contain at least $k + 1$ low positions. Whenever $k + 1 < m$, pick $k + 1$ such positions. Their total mass is at most $x$, so the remaining $m - k - 1$ positions have average mass at least $w = (1 - x)/(m - k - 1)$. If $w \ge x$, some $p_i \ge x$, contradiction. Otherwise let $v = x/(k + 1) < e < w < x$. The function $g(p)=p(1-p)/(x-p)$ has $g''(p)=2x(1-x)/(x-p)^3>0$.
Apply Jensen's inequality within the two groups. Transferring mass
from the group with larger mean to the one with smaller mean decreases
this lower bound until the first group has mass $x$. Thus
\[
    x \;\ge\; \E[z] \;=\; \sum_{i=1}^m p_i w_i \;\ge\; b \sum_{i=1}^m g(p_i)
    \;\ge\; b\!\left[x \frac{1 - v}{x - v} + (1 - x)\frac{1 - w}{x - w}\right].
\]
If the right-hand side strictly exceeds $x$, then $(x, b)$ is excluded.

\smallskip
\noindent\emph{Exclusion 4 (Integrality of $h$ combined with~\eqref{eq:master-pair}).} Since $h$ is an integer, $h(h - 1) \ge 2kh - k(k + 1)$ for $k = \lfloor mx \rfloor$. By convexity of $p \mapsto (1 - p)/(x - p)$ and~\eqref{eq:wi-lower}, $\E[h] = \sum_i w_i \ge m b (m - 1)/(mx - 1)$. Hence
\[
    \sum_{i \ne j} (c_{ij} - b) \;=\; \E[h(h - 1)] - m(m - 1) b \;\ge\; R := \frac{2kmb(m-1)}{mx - 1} - k(k + 1) - m(m - 1)b.
\]
For any $i \ne j$, writing $a_i = \max(0, e - p_i)$ gives $p_i p_j \ge (e - a_i)(e - a_j) \ge e^2 - e(a_i + a_j) \ge e^2 - e\sqrt{2V}$ by Cauchy--Schwarz, so $p_i p_j \ge \max(0, e^2 - e\sqrt{2V})$. When $R > 0$, substituting into~\eqref{eq:master-pair} and multiplying by $m^2$ yields
\[
    D m^2 \;\ge\; L m^2 V + R \max\!\big(0,\, 1 - m\sqrt{2V}\big)
    \;\ge\; u - \frac{u^2}{2L}, \qquad u = \min(R, L),
\]
where the second step minimizes the quadratic $\tfrac{1}{2} L s^2 + R \max(0, 1 - s)$ over $s = m\sqrt{2V} \ge 0$. Thus $D m^2 < u - u^2/(2L)$ excludes $(x, b)$.

\smallskip
\noindent\emph{Exact continuum verification.} Because $1/H(m, x)$ is increasing in $x$, any violation of Lemma~\ref{lem:pair} on a subinterval $[\ell, r] \subseteq [0, t]$ implies a violation of the required upper bound at the relaxed parameters $(x,b)=(r,1/H(m,\ell))$. More explicitly, all pair weights would be at least $b$ while every low mass would be at most $r$. The exact rational script \texttt{thirtyone.py} recursively bisects $[0, t]$ for each integer $2 \le m \le 31$ and certifies every subinterval via Exclusions~1--4 (using $6{,}444$ terminal intervals of maximum depth $20$, with zero floating-point tolerances).
\end{proof}

\begin{proof}[Proof of Theorem~\ref{thm:rankings}(b) ($M \le 31$)]
Suppose $K(m, x) > 0$ is a guaranteed reciprocal bound with $r - 1$ choices left (so $r - 1$ draws leave at most $1/K(m, x)$ of the current weight), and suppose $K$ is nonincreasing in each variable and jointly convex on $2 \le m \le 31$, $0 < x \le t$. To lift to $r$ choices, compress the lottery to at most $m$ candidates and draw one of mass $p$, yielding surviving count $m'$, relative weight $w$, and cap $x' = (x - p)/(1 - p)$. Unless some branch already reaches $W = 0$, we have $m' \ge 2$, $x' > 0$, $\E[w] \le x$, $\E[m'] \le mx$, and (by concavity and monotonicity of $(x-p)/(1-p)$ together with $\E[p] \ge 1/m$)
\[
    \E[x'] \;\le\; \frac{mx - 1}{m - 1}.
\]
Averaging $w \ge (\min_{\text{draws}} w/K(m', x')) \cdot K(m', x')$ and applying Jensen's inequality to $K$ yields
\begin{equation}\label{eq:lift}
    \min_{\text{draws}} \frac{w}{K(m', x')}
    \;\le\; \frac{\E[w]}{\E[K(m', x')]}
    \;\le\; \frac{x}{K\!\left(mx,\, \frac{mx - 1}{m - 1}\right)}.
\end{equation}
Only the analytic function $K$ is evaluated at a noninteger count. If a branch with zero surviving weight exists, the bound is automatic. Applying~\eqref{eq:lift} to $K = H$ (which is affine, hence convex and decreasing) gives the three-choice reciprocal guarantee
\[
    J(m, x) \;=\; \frac{H\!\left(mx,\, \frac{mx - 1}{m - 1}\right)}{x}
    \;=\; \frac{A + C/(m - 1)}{x} - B m - \frac{C m}{m - 1}.
\]
Direct differentiation confirms that $J$ is decreasing in both $m$ and $x$ on $2 \le m \le 31$, $0 < x \le t$, with positive diagonal second derivatives and Hessian determinant having the sign of $4(1 - x)\big(A(m - 1) + C\big) - C > 0$ (already positive at $m = 2$, $x = t$). Thus $J$ is jointly convex, and~\eqref{eq:lift} applies a second time.

For $M<31$ part (a) already suffices. Starting from $m_0 = 31$, $x_0 = t = 3159/5000$, iterate $m_{i+1} = m_i x_i$ and $x_{i+1} = (m_i x_i - 1)/(m_i - 1)$ twice to obtain $(m_1, x_1)$ and $(m_2, x_2)$. Corollary~\ref{cor:cut-reduction} yields a quartet $S$ with
\[
    Q(S) \;\le\; 1 - t + \frac{t x_1}{H(m_2, x_2)}
    \;=\; \frac{574963146737743928621413}{1149931758740342011465000}
    \;<\; 0.499998. \qedhere
\]
\end{proof}

\section{Equal voters and intersections}\label{sec:equal}
Suppose that every committee of size at most four faces opposition from at least
$h$ voters. For strict winning take $h=\lceil n/2\rceil$, and for weak
winning take $h=\lfloor n/2\rfloor+1$. We seek a contradiction for a suitable
integer $j$.

\begin{lemma}[Limiting lottery]\label{lem:limit}
Fix $0<j<n$ with $a=h+j+1-n>0$. There exist subsets $A_i$ of the $n$ voters,
one for each candidate in a lottery of support size at most
$\min(M,|C|)$, such that
\begin{enumerate}[label=(\roman*)]
\item $|A_i|\le j$ for every supported candidate,
\item every voter belongs to a random $A_i$ with probability at most $t=j/n$,
\item every four sets have at least $a$ common voters, allowing repetitions.
\end{enumerate}
\end{lemma}
\begin{proof}
Apply Lemma~\ref{lem:cut} to the distinct rankings with weights proportional
to multiplicity at $t+\delta$, where $0<\delta<1/n$. Use the same pivot for
identical rankings. Let $A_i$ consist of the voters ranking $i$ strictly
below their pivot. A supported candidate belongs to at most
$\lfloor j+n\delta\rfloor=j$ low sets. Any challenger is strictly above
the pivot on at most $n-j-1$ ballots. Of the $h$ opponents of a committee,
at least $a$ must therefore rank the whole committee below the pivot.
This also applies to a tuple with repeated names.

Compress on the $M$ distinct rankings by Lemma~\ref{lem:compress}.
Membership probabilities are still at most $t+\delta$ and the support
only shrinks. As $\delta\downarrow0$, take a subsequence on which the
pivots and support are fixed and the probability vector converges.
Discard zero limiting masses. All three conditions follow.
\end{proof}

\paragraph{A recursive test.}
Let $F_k(m,a)$ be the least possible maximum point-inclusion probability
for a random subset of $m$ points whose supported sets have all $k$-fold
intersections of size at least $a$, with repetitions allowed. Set $F_k(m,a)=1$
for $m\le a$, including the infeasible cases. Otherwise the minimum exists
by finiteness of the possible families and compactness of each probability
simplex. Adding unused points changes neither the intersections nor the
maximum inclusion probability. Thus $F_k(m',a)\ge F_k(m,a)$ for $m'\le m$.
By averaging, $F_1(m,a)=a/m$ for $m>a$, attained by uniform $a$-subsets.

\begin{lemma}[Slope test]\label{lem:Fk}
For $k\ge2$, let $f_u\le F_{k-1}(u,a)$ for $0\le u\le m$.
If $0<T<1$ and some $c\ge0$ satisfies
\begin{equation}\label{eq:Fk-test}
 \frac{1-f_u}{T-f_u}>m+c(mT-u)
 \qquad\text{for every }u\text{ with } f_u<T,
\end{equation}
then $F_k(m,a)>T$.
\end{lemma}
\begin{proof}
Suppose the maximum inclusion probability is at most $T$.
Compress to at most $m$ sets by Lemma~\ref{lem:compress}.
Fix a supported set of size $u_i$ and mass $p_i>0$. Repetition gives
$u_i\ge a\ge1$, so each of its points has inclusion probability at least
$p_i$. Thus $p_i\le T<1$. Delete this atom, restrict the remaining sets
to its points and renormalize. All $(k-1)$-fold intersections in the
restriction have size at least $a$, so
\[
 f_{u_i}\le\frac{T-p_i}{1-p_i}<T,
 \qquad \frac1{p_i}\ge\frac{1-f_{u_i}}{T-f_{u_i}}.
\]
Averaging over $i$ with weights $p_i$ gives
$m\ge\E[1/p_i]>m+c(mT-\E u_i)\ge m$, a contradiction.
\end{proof}

Delete a largest atom of the lottery in Lemma~\ref{lem:limit}, of mass
$\alpha\ge1/n$, and restrict to its set, padding to $j$ points if needed.
The remaining sets $B_i$ have every triple intersection of size at least
$a$. The new masses $p_i$ sum to one. Write
\begin{equation}\label{eq:restriction}
 q=\frac{\alpha}{1-\alpha},\qquad
 T=t-(1-t)q=\frac{t-\alpha}{1-\alpha}
 \le T_0:=\frac{j-1}{n-1}.
\end{equation}
Each $p_i\le q$ and each point has inclusion probability at most $T$.
In particular, $F_3(j,a)>T_0$ suffices to exclude the original election.
One can also use a greedy test. Starting with $r_0=j$, choose a new set
at each step by averaging under the original lottery. After three more
choices there are at most $r_3$ common points, where
$r_{i+1}=\lfloor jr_i/n\rfloor$. If $r_3<a$ we are done.

\paragraph{Verification of the first ranges.}
The script \texttt{verify.py} tries both tests. For the slope test it rounds
$F_1$ down to a multiple of $1/N$, $N=10^8$, then certifies lower bounds
for $F_2$ and $F_3$ in turn. At a trial $T=b/N$, using $f_u=d_u/N<b/N$,
it intersects the half-lines in $c/N$ given by
\[
 N-d_u-m(b-d_u)>(c/N)(mb-Nu)(b-d_u).
\]
All comparisons are between integers. Search only supplies the trial values.
Each positive bound used is checked again at its own value.
For example, $n=97$, $j=63$, $h=49$ give $a=16$ and
$F_3(63,16)\ge0.64590065>62/96$.
The tests certify all odd $n\le93$ and $n=97$, all even $n\le78$
for strict winning, and all even $n\le114$ for weak winning.
The smallest size tested is $n=2$. The file \texttt{anc/verify.txt}
records the quota and test for each case.
The next four sections prove the remaining entries in Theorem~\ref{thm:voters}.

\section{A second compression for 80 and 82 voters}\label{sec:even}
For the next two even sizes we need the average size of a set and the
largest probability of a set of a given size. Compressing again after
the first restriction reduces the number of sets in these averages.

\begin{proposition}\label{prop:even}
A strictly winning committee of at most four exists for $n=80$ and $n=82$.
\end{proposition}
\begin{proof}
Set $h=n/2$ and $j=h+10$, so $a=11$. After~\eqref{eq:restriction}
compress again on the $j$ points. In this proof $p_i$ denotes the
\emph{new} masses on at most $j$ sets, and we use only the cap $T_0$.
The individual bound $p_i\le q$ need not survive this compression.
Write $u_i=|B_i|$ and $c_{ik}=|B_i\cap B_k|$. The triples still meet in
at least 11 points. Summing the pointwise bound over $B_i\cap B_k$ gives
\begin{equation}\label{eq:triple}
 c_{ik}T_0\ge c_{ik}(p_i+p_k)+11(1-p_i-p_k) \qquad(i\ne k).
\end{equation}
Thus $c_{ik}\ge18$ since $17T_0<11$, and $c_{ik}=18$ requires
$p_i+p_k\le L:=(18T_0-11)/7$.
Write $r=jT_0-31$ and $z=1/200$. The constants are
\[
\begin{array}{c|ccccc}
 n&j&T_0&r&L&L-z\\ \hline
 80&50&49/79&1/79&13/553&13/553-1/200\\
 82&51&50/81&13/27&1/63&1/63-1/200
\end{array}
\]

\emph{Small sets.} Each $u_i\ge30$ since $u_i T_0\ge18$ and
$29T_0<18$. We use $F_2(30,11)>0.61835$.
For a direct check in Lemma~\ref{lem:Fk}, take $T=0.61835$ and $c=43$.
Only $u\ge18$ need consideration. Substituting $f_u=11/u$ works at
18 and 19, and the right side is negative from 20 onwards.
Deleting a size-30 set would force
$0.61835<(T_0-p_i)/(1-p_i)$. This is impossible at 82 voters,
and at 80 it gives $p_i<z$.

\emph{Large sets.} We have $\sum_i p_i u_i\le31+r$.
At 80 voters the mass on sizes at least 32 is at most $r$ plus the mass
on size 30. At 82 voters the total excess
$\sum_i p_i(u_i-31)$ is at most $r$. Moreover any size-32 set at
82 voters has mass at most $b=0.058$. Indeed, if $p_i>b>L$, then
$c_{ik}\ge19$ for every $k\ne i$, giving
$32T_0\ge19+13p_i>19+13b$, which is false.

\emph{The largest size-31 mass.} Let $P$ be the maximum mass on a size-31
set, or zero if there is none. Call a supported set light if its mass is at most $z$ and let $l$ count these sets. For any upper bound $w\ge P$ in the ranges indicated, we have
\begin{align}
 1&\le(50-l)w+2zl+r &&(n=80,\ w\ge 2z),\label{eq:80}\\
 1&\le(51-l)w+zl+r(1-w/b) &&(n=82,\ z\le w\le b/2).\label{eq:82}
\end{align}
For~\eqref{eq:80}, the light sets have mass at most $zl$, and sizes at least 32 have mass at most $r+zl$. Every other set has size 31. For~\eqref{eq:82} a nonlight set of size
$u_i\ge32$ satisfies
$p_i\le w+(1-w/b)(u_i-31)p_i$.
For size 32 this follows from $p_i\le b$, and for larger sizes from
$1-w/b\ge1/2$. Summing gives the stated bound.

If $P\le L-z$, substitute $w=L-z$ in the appropriate inequality.
Both right sides are largest at $l=0$ and strictly less than one there.
Hence $P>L-z$. Take a size-31 set of mass $P$. By~\eqref{eq:triple}
only sets of mass at most $L-P<z$ can meet it in 18 points. Summing
the cap over its 31 points gives
\[
 31T_0\ge19+12P-l(L-P)_+,
 \qquad P\le w_l:=\frac{31T_0-19+lL}{12+l}.
\]
Indeed $P\ge L$ would give $12P\le31T_0-19<12L$.
The values $w_l$ lie between $(31T_0-19)/12$ and $L$, so they are
admissible in~\eqref{eq:80} or~\eqref{eq:82}.
Subtract the corresponding right side at $w=w_l$ from one and multiply
by $12+l$. For 80 and 82 voters respectively the resulting quadratics are
\[
 \frac{747l^2-4436l+25200}{55300},\qquad
 \frac{137}{12600}l^2-\frac{205787}{2466450}l+\frac{26869}{63423}.
\]
Both have positive leading coefficient and negative discriminant.
This contradicts~\eqref{eq:80} and~\eqref{eq:82}, respectively.
\end{proof}

\section{Using the largest mass}\label{sec:atom}
\subsection{A test for 99, 103 and 118 voters}
Here we retain the distribution in~\eqref{eq:restriction} without further
compression, so $p_i\le q$. Pad its list of masses with zeros to length
$n-1$. Only positive masses are called atoms. Let $f_u$ and $g_j$ be
certified lower bounds for $F_2(u,a)$ and $F_3(j,a)$. We have
\begin{equation}\label{eq:q-range}
 \frac1{n-1}\le q\le\frac{t-g_j}{1-t},\qquad
 f_{u_i}<T,\qquad p_i\le z_{u_i}(T):=\frac{T-f_{u_i}}{1-f_{u_i}},
\end{equation}
where the last two inequalities apply to atoms of size $u_i=|B_i|$.
They follow by deleting that atom and restricting to its set once more.

\begin{proposition}[Largest-atom mass-deficit test]\label{prop:deficit}
Partition the feasible interval~\eqref{eq:q-range} for $q$ into subintervals $[\ell, r]$. On a subinterval $[\ell, r]$, let $U = t - (1 - t)\ell \ge T$ and $D = (n - 1)r - 1$. Suppose there is an integer $k \in \{0, \dots, j\}$ such that $z_u(U) < \ell$ for all $u < k$ with $f_u < U$, and let
\[
    R \;=\; \max_{\substack{u < k \\ f_u < U}} (k - u)\,\frac{z_u(U)}{\ell - z_u(U)}
\]
(with $R = 0$ if the set is empty). If $k - j U - R D > 0$, then no valid lottery can have $q \in [\ell, r]$.
\end{proposition}

\begin{proof}
For every atom with $u_i<k$ we have
$p_i\le z_{u_i}(U)<\ell\le q$, so $(k-u_i)p_i\le R(q-p_i)$.
This inequality is vacuous if there are no such atoms. Therefore
\[
 k-jU\le k-\sum_i p_i u_i\le
 \sum_{i:\,u_i<k}(k-u_i)p_i\le R\sum_{i=1}^{n-1}(q-p_i)\le RD,
\]
a contradiction.
\end{proof}

The script \texttt{atom\_99\_103\_118.py} divides the interval
in~\eqref{eq:q-range} into the indicated number of equal pieces.
The last column is a strict lower bound over all pieces.
\begin{center}
\begin{tabular}{@{}rrrrrrr@{}}
\toprule
$n$ & $j$ & $h$ & $a$ & $k$ & Pieces & $k-jU-RD$\\
\midrule
99&63&50&15&40&1&$>0.13304$\\
103&65&52&15&41&4&$>0.09475$\\
118&73&60&16&45&4&$>0.00120$\\
\bottomrule
\end{tabular}
\end{center}
The two odd cases give strict winning. At 118 voters we exclude
opposition by 60 voters, which gives weak winning.

\subsection{A second use of the mass deficit}

\begin{proposition}\label{prop:84}
Every election with 84 equally weighted voters admits a strictly
winning committee of at most four.
\end{proposition}
\begin{proof}
Take $h=42$, $j=52$ and $a=11$. In~\eqref{eq:restriction},
$T=(13-8q)/21\le51/83$. Every set has size at least 31 since
$F_2(30,11)>0.61835$ by Section~\ref{sec:even}. The average size is
at most $52T<32$, so sets of size 31 have total mass at least
$K=32-52T>0$. Let $P$ be their largest mass and $D=83q-1$.
The deficit on these sets gives
\[
 D\ge K(q/P-1),\qquad P\ge b:=qK/(D+K).
\]
Now fix a size-31 set of mass $P$. As in~\eqref{eq:triple}, every
other set meets it in at least 18 points since $17T<11$, and equality
requires mass at most $L-P$, where $L=(18T-11)/7$.
Let $S$ be the mass meeting the fixed set in 18 points. Summing
the pointwise cap over the 31 points yields
\[
 S\ge19+12P-31T\ge F:=19+12b-31T.
\]
Put $r=L-b$. If $F>0$ then $S>0$ and $r>0$. Each contributing
atom has mass at most $r$. Using the same total deficit again gives
$(q-r)S\le Dr$. We will show $F>0$, $q-r>0$ and $(q-r)F>Dr$,
a contradiction.

For completeness, substitute $q=(1+D)/83$ and put $G=D+K$. Then
\begin{align*}
 3038049\,GF &=4(3528-8631D+160066D^2),\\
 7088781\,G(q-r)&=5292+62874D+229807D^2,\\
 21536064028269\,G^2\bigl((q-r)F-Dr\bigr)
 &=74680704+1999905012D^2\\
 &\quad+D(C-AD^2+BD^3),
\end{align*}
where $C=876757392$, $A=126512090061$ and $B=613826347240$.
The first quadratic has negative discriminant. The second has positive
coefficients. For $D\ge0$ the cubic in parentheses has minimum
$C-4A^3/(27B^2)>0$ at $D=2A/(3B)$. This proves all three signs.
\end{proof}

\section{A rank bound for 95 voters}\label{sec:rank}

After restricting to a set of voters, we can also use the dimension of
the space spanned by the remaining incidence vectors. We first give
a diagonal dominance argument. The next section uses a trace inequality
to count sets of different sizes together.

\begin{proposition}\label{prop:95}
Every election with 95 equally weighted voters has a strictly winning
committee of at most four.
\end{proposition}
\begin{proof}
Take $j=58$, $h=48$ and $a=12$. Use the restriction
in~\eqref{eq:restriction} without further compression and write
$u_i=|B_i|$, $c_{ik}=|B_i\cap B_k|$. Lemma~\ref{lem:Fk} gives
\[
 F_3(58,12)\ge0.60612546,\quad
 F_2(33,12)\ge0.61078604,\quad F_2(34,12)\ge0.60598265.
\]
By~\eqref{eq:q-range}, $1/94\le q<q_*=0.01130$.
Since $T\le57/94$, padding excludes sizes below 34, and each size-34
set has mass at most $z=0.001017$. Put $D=94q-1$ and $R=Dz/(q-z)$.
The calculation in Proposition~\ref{prop:deficit} bounds the mass of
size-34 sets by $R$. Thus the mass above size 35 is at most $58T-35+R$.

\emph{Which sets contribute to the rank?}
Put $d=28$ and $\ell=(35T-21)/d$. Summing the pointwise cap over a
pairwise intersection as in~\eqref{eq:triple} gives
$c_{ik}T\ge12+(c_{ik}-12)(p_i+p_k)$ for $i\ne k$. Thus $c_{ik}\ge20$,
and equality implies $p_i+p_k\le(20T-12)/8=2\ell$.
For $y\ge\ell$ let $S(y)=\sum_{p_k\le2\ell-y}p_k$. Define the cutoff
\[
 \tau=\max\bigl(\{\ell\}\cup
 \{p_i:u_i=35,\ p_i>\ell,\ d(p_i-\ell)\le S(p_i)\}\bigr).
\]
We have $z<\ell(q_*)\le\ell\le\ell(1/94)<1/94$.
Write $x=\tau-\ell$ and $B=\sum_{p_i\le\tau}p_i$. By definition,
$S(\tau)\ge dx$, so $\ell-x>0$.

Let $I$ consist of the size-35 sets with $p_i>\tau$. For $i\in I$
the sets meeting $B_i$ in 20 points have total mass at most
$S(p_i)<28p_i-(35T-21)$ and lie outside $I$. Summing the cap over
$B_i$ and subtracting 21 gives
\[
 14p_i+\sum_{k\in I\setminus\{i\}}p_k(c_{ik}-21)
 \le35T-21+S(p_i)<28p_i .
\]
Hence $(c_{ik}-21)_{i,k\in I}$, multiplied on both sides by
$\operatorname{diag}(p_i)$, is strictly diagonally dominant with
positive diagonal. It is positive definite, as follows by applying
$2|ab|\le a^2+b^2$ to the cross terms. Undoing the scaling and adding
$21\one\one^\top$ gives a positive definite Gram matrix of vectors in
$\R^{58}$. Thus $|I|\le58$.

\emph{How much mass can the cutoff remove?}
The part $S(\tau)$ of $B$ consists of masses at most $\ell-x$.
Summing the deficits $q-p_i$ gives
\[
 D\ge S(\tau)\left(\frac{q}{\ell-x}-1\right)
       +(B-S(\tau))\left(\frac{q}{\tau}-1\right).
\]
Multiply by $\tau$ and use $S(\tau)\ge dx$ to obtain
$B(q-\tau)\le D\tau-2dqx^2/(\ell-x)$.
For $r=U=0.18$, expanding $(x-r(\ell-x))^2\ge0$ gives
$x^2/(\ell-x)\ge(2r+r^2)x-r^2\ell$. Consequently
\[
 (B-U)(q-\tau)\le P(q)+G(q)x,\qquad
 \begin{aligned}
 P(q)&=(D+U+2dqr^2)\ell-Uq,\\
 G(q)&=D+U-2dq(2r+r^2).
 \end{aligned}
\]
Here $G$ is increasing and $P$ is concave. At $q_*$ we have
$P<-0.00002$, $P'>0.42$ and $G<-0.006$. Both functions are therefore
negative on our interval. Since $\tau\le q$, we get $B<U$.
Finally $1-(58T-35)-R-58q$ is decreasing, since $R$ is increasing
by $94z<1$. Its value at $q_*$ exceeds $0.1831$. Thus
\[
 q|I|\ge1-(58T-35)-R-B>58q,
\]
contradicting the rank bound. The endpoint checks are in \texttt{rank.py}.
\end{proof}

\section{A trace bound for 101 and 116 voters}\label{sec:trace}

At 101 voters we restrict to 64 points. The restricted sets have size at
least 40 and mean size at most $40.32$. Counting only the size-40 sets
can leave too few vectors to contradict the dimension bound. We will
also count the size-41 sets, assigning each vector a coefficient that
depends on its mass and size. The same argument works at 116 voters
with sizes 44 and 45.

\begin{proposition}\label{prop:trace}
A committee of at most four is strictly winning for $n=101$ and
weakly winning for $n=116$ in every equal-weight election of the
respective size.
\end{proposition}

\subsection{The two incidence matrices}

Assume failure and use Lemma~\ref{lem:limit} with the following
parameters. Here $u$ is the minimum size after restriction and $v$
is the value we will subtract from the Gram matrix.
\begin{center}
\begin{tabular}{@{}rrrrrrrrrr@{}}
\toprule
$n$ & $h$ & $j$ & $a$ & $u$ & $v$ & $W_0$ & $\epsilon$ & $\delta$ & $\theta_0$\\
\midrule
101 &51&64&15&40&25&89.25&0.0028&0.0097&1\\
116 &59&72&16&44&27&108.5&0.0027&0.0031&$1/2$\\
\bottomrule
\end{tabular}
\end{center}
Scale all probabilities by dividing by the largest mass $\alpha$.
Write $x_i$ for the resulting masses, so $0<x_i\le1$ and
$\sum_i x_i=1/\alpha=W+1$. We have $W\le n-1$ and each voter has
inclusion weight at most $t(W+1)$, where $t=j/n$.

The original sets $A_i$ satisfy, for $i\ne k$,
\begin{equation}\label{eq:full}
\begin{aligned}
 W&\ge W_0,\qquad |A_i|\ge j-1,\qquad
 |A_i|=j-1\ \Longrightarrow\ x_i<\epsilon(W+1),\\
 s_{ik}:=|A_i\cap A_k|&\ge u-1,\qquad
 s_{ik}=u-1\ \Longrightarrow\ x_i+x_k<\delta(W+1).
\end{aligned}
\end{equation}
Indeed, deleting one or two atoms of total \emph{probability} $p$ and
restricting to their common points leaves a pointwise cap
$(t-p)/(1-p)$. The denominator is positive since all supported sets
meet pairwise and $t<1$. Apply $F_3$ or $F_2$, respectively. The
following lower bounds, in units of $10^{-8}$, follow from
Lemma~\ref{lem:Fk}. We suppress the argument $a$.
\begin{center}
\begin{tabular}{@{}rrrrrr@{}}
\toprule
$n$ & $F_3(j-2)$ & $F_3(j-1)$ & $F_3(j)$ & $F_2(u-2)$ & $F_2(u-1)$\\
\midrule
101&63495477&63263574&62955926&63417394&63009514\\
116&62290379&61968022&61719453&62334296&61953827\\
\bottomrule
\end{tabular}
\end{center}
Each lower bound $g$ in the table forces $p\le(t-g)/(1-g)$ for the corresponding restriction. For the largest atom
the column for $F_3(j)$ thus gives $W\ge(1-t)/(t-g)$.

Choose one atom, indexed by 0, of scaled mass
$\theta=x_0\ge\theta_0$. Since $\theta_0/n>\max(\epsilon,\delta)$,
we have $|A_0|=j$. Restrict the remaining sets to $B_i=A_0\cap A_i$.
Write $m_i=|B_i|\ge u$, $c_{ik}=|B_i\cap B_k|$ and $f_{ik}=c_{ik}-v$.
In the rest of this section sums omit the chosen atom unless stated
otherwise. The total mass and pointwise cap are now
\[
 Y=W+1-\theta,\qquad P=t(W+1)-\theta .
\]
Consequently $\sum_i x_i(m_i-u)\le jP-uY$ and
$\sum_i(1-x_i)\le n-1-W$. No second compression is used.

\subsection{Three inequalities for a row}

For $i\ne k$, the triple-intersection property of the restricted
family gives
\[
 c_{ik}P\ge aY+(c_{ik}-a)(x_i+x_k).
\]
Since $c_{ik}\ge a$, $P/Y\le t$ and $(v-2)t<a$, we have $f_{ik}\ge-1$. For example, at 101 voters
$23t<15$, so $c_{ik}\ge24$. When $f_{ik}=-1$ we have
\begin{equation}\label{eq:negpair}
 x_i+x_k\le w:=\frac{(v-1)P-aY}{v-1-a}.
\end{equation}
Fix a row $i$ and abbreviate $m=m_i$, $x=x_i$, $d=m-v$.
First, summing the cap over $B_i$ gives
\begin{equation}\label{eq:Mrow}
 \sum_{k\ne i}x_k f_{ik}\le M:=mP-vY-dx .
\end{equation}
Second, let $S$ be the total mass with $f_{ik}=-1$ and
$r=(w-x)_+$. Each such mass is at most $r$. Hence $S\le Y$, and
$S\le(n-1-W)r/(1-r)$ when $r<1$, by summing $1-x_k$.
Call the smaller available upper bound $R$. In particular
\begin{equation}\label{eq:positive}
 x_k f_{ik}\le M+R\qquad (f_{ik}>0).
\end{equation}

For 101 voters and $m=40$ we need a refinement. Here
$40P-25Y=15w$ and $w=(35W-1480)/1515>1$. A negative entry also limits the
\emph{positive} entries of its row.
\begin{lemma}\label{lem:excess}
For $n=101$ and $m=40$, with
$\lambda=9\max\{1/100,(1-r)/(100-W)\}$, we have
\begin{equation}\label{eq:Hrow}
 \sum_{k\ne i}x_k(f_{ik}-6)_+ +\lambda S\le 9r.
\end{equation}
At $W=100$ take $\lambda=9/100$.
\end{lemma}
\begin{proof}
If $S=0$, use $(f-6)_+\le9f/15$ for $0\le f\le15$ and
$M=15r$. Otherwise take a negative neighbor $b$ of largest mass
$y=x_b$. On the 24 points of $B_i\cap B_b$, the two sets themselves
contribute $24(x+y)$. Every other set contributes at least 15 points,
and at least $c_{ik}-16$ because only 16 points of $B_i$ lie outside
$B_b$. The excess above 15 is therefore at least $(f_{ik}-6)_+$.
It follows that the sum in~\eqref{eq:Hrow} is at most
$24P-15Y-9(x+y)=9(r-y)$. Also $S\le100y$ and
$(1-r)S\le (100-W)y$, since $y\le r$ and
$(1-y)S\le y\sum_{k\ne i}(1-x_k)$. Thus $\lambda S\le9y$.
\end{proof}

Third, the voters outside $A_0$ give information about large positive
entries. Let $b_0=u$ for 101 and $b_0=u+1$ for 116. Set
$\sigma_i=\mathbf1_{\{x_i<\epsilon(W+1)\}}$.
Inclusion--exclusion on $A_0,A_i,A_k$ gives
\begin{equation}\label{eq:outside}
 (f_{ik}-g_{ik})_+\le(s_{ik}-b_0)_+,\qquad
 g_{ik}=n-3j+m_i+m_k+b_0-v+\sigma_i+\sigma_k .
\end{equation}
We will use an upper bound $J$ on
$\sum_{k\ne i}x_k(s_{ik}-b_0)_+$.

For 101 voters we can take, with $s=(\delta(W+1)-x)_+<1$,
\begin{equation}\label{eq:Jrow}
 J=(j^2/n-u)(W+1)-(m-u)-(j-u)x+(100-W)s/(1-s).
\end{equation}
Indeed, summing the original cap over $A_i$ and removing the terms
for $0$ and $i$ gives at most $|A_i|(t(W+1)-x)-m$.
Use $|A_i|\le j$, subtract $u(Y-x)$, and restore the mass of
intersections of size $u-1$. By~\eqref{eq:full} that mass is at most
$(100-W)s/(1-s)$.

For 116 voters the following bound will be proved first, using only
the first two row inequalities. For \emph{each} original atom $i$
with $x_i\ge1/2$, summing over all other original atoms, we claim
\begin{equation}\label{eq:aux116}
 E_i:=\sum_{k\ne i}
   x_k(s_{ik}-45)_+\le10+120(1-x_i).
\end{equation}
Once this is proved we may take $J=10+120(1-x)$ for $x\ge1/2$.
We use no third inequality at smaller $x$.

\subsection{Converting the row inequalities into a trace bound}

Choose nonnegative coefficients $z_i$ and put
$L=\operatorname{diag}(\sqrt{x_i z_i})$. Write $X$ for the matrix
whose columns are the indicators of the $B_i$. The symmetric matrix
\[
 K=L(X^\top X-v\one\one^\top)L
\]
has at most $j$ positive eigenvalues. Indeed, its quadratic form is
nonpositive on $\ker(XL)$, a subspace of codimension at most $j$.
Since $2s-s^2\le1$ for positive $s$ and $2s-s^2\le0$ for $s\le0$,
\begin{equation}\label{eq:trace}
 j\ge 2\operatorname{tr}K-\operatorname{tr}(K^2)
 =\sum_i x_i(2d_i z_i-x_i d_i^2 z_i^2)
 -2\sum_{i<k} x_i x_k z_i z_k f_{ik}^2 ,
 \qquad d_i=m_i-v .
\end{equation}
Each diagonal contribution has the form $2s-s^2$ with $s=x_i d_i z_i$.
It is largest at $s=1$. Increasing a coefficient also increases the
pair terms, which we bound by splitting each between the two rows.

Write $H_i(f)=\mathbf1_{\{f=-1\}}$ and $H_i^*=R_i$ except in
Lemma~\ref{lem:excess}, where $H_i(f)=(f-6)_++\lambda_i\mathbf1_{\{f=-1\}}$
and $H_i^*=9r_i$. Thus $\sum_{k\ne i}x_k H_i(f_{ik})\le H_i^*$.
Choose nonnegative $b_i,c_i,e_i$, with $e_i=0$ whenever the third
inequality is unused. For each pair require, at $f=f_{ik}$,
\begin{equation}\label{eq:pairtest}
 2 z_i z_k f^2 \le (b_i+b_k)f+c_i H_i(f)+c_k H_k(f)
                         +(e_i+e_k)(f-g_{ik})_+ .
\end{equation}
For each row require, at $x=x_i$, $m=m_i$ and $d=m-v$,
\begin{multline}\label{eq:rowtest}
 2d z_i-xd^2 z_i^2-b_i M_i-c_i H_i^*-e_i J_i\\
 \ge A-B(m-u)-C(1/x-1)+\eta(m-u-1)_+ ,
\end{multline}
where $A,B,C\ge0$ and $B\ge\eta\ge0$. Terms with zero coefficient
may be omitted. Multiplying~\eqref{eq:pairtest} by $x_i x_k$ and
summing over unordered pairs bounds the final term of~\eqref{eq:trace}
in absolute value by $\sum_i x_i(b_iM_i+c_iH_i^*+e_iJ_i)$.
Multiplying~\eqref{eq:rowtest} by $x_i$ and summing now yields
\begin{equation}\label{eq:conclusion}
 j\ge AY-B(jP-uY)-C(n-1-W)+\eta\sum_i x_i(m_i-u-1)_+ .
\end{equation}

There are three applications. For the auxiliary bound at 116 take
$\eta=1/2$, all $e_i=0$, and any $\theta\ge1/2$. The final sum
in~\eqref{eq:conclusion} is then $E_0$. If~\eqref{eq:aux116} fails
at the chosen atom, replace $E_0$ by $10+120(1-\theta)$ to obtain
a contradiction below. This proves~\eqref{eq:aux116} at every eligible
atom by choosing it as atom 0. In the two main applications take
$\eta=0$ and $\theta=1$, and use the third inequality as indicated.

\subsection{Finite certificates}\label{sec:cert}
We detail the verification to make the passage from a continuum of
masses to a finite list of inequalities reproducible.
The files \texttt{trace101\_data.txt} and \texttt{trace116\_data.txt}
partition the parameter ranges into closed boxes
$W\in[L_0,L_1]$, $\theta\in[t_0,t_1]$ with overlapping boundaries.
For each box the files give $A,B,C$, a partition of $[0,1]$ and
four coefficients $(z_i,b_i,c_i,e_i)$ for each mass interval and each
of the three sizes $u,u+1,\ge u+2$. At a shared endpoint either
interval may be used. In the final size class $z_i=b_i=e_i=0$,
so~\eqref{eq:rowtest} is hardest at $m=u+2$ since $B\ge\eta$.

Use $Y_*=L_1+1-t_0$, $P_*=t(L_1+1)-t_0$, $D_*=n-1-L_0$.
Substitution of $P_*,Y_*$ together in $jP-uY$, $w$ and $M$ gives
upper bounds. Their coefficients of $W$ are nonnegative, and those of
$\theta$ are nonpositive, by the parameter table. Write $w_*$ for the
resulting bound on $w$. In~\eqref{eq:Jrow} replace $W+1$ by $L_1+1$
and $100-W$ by $D_*$. In~\eqref{eq:outside} use
$\mathbf1_{\{l<\epsilon(L_1+1)\}}$ in place of $\sigma_i$ on a mass
interval $[l,\rho]$. Increasing $g_{ik}$ preserves the upper bound
in~\eqref{eq:outside}.

For the second row inequality use $r_*(x)=(w_*-x)_+$. If
$r_*(l)\ge1$ or $D_*r_*(l)\ge Y_*(1-r_*(l))$, bound $R$ by
$Y_*$ throughout the interval. Otherwise use
$D_*r_*(x)/(1-r_*(x))$. In the special case of Lemma~\ref{lem:excess}
use $9r_*(x)$ on the right and the constant
$9\max\{1/100,(1-r_*(l))/D_*\}$ on the left. This coefficient is
valid directly from $S\le100y$ and $(1-r_*(l))S\le D_*y$ in that proof,
including when $W=100$.

The upper bounds on the row costs are convex in $x$, since
$y/(1-y)$ is convex and increasing for $0\le y<1$.
Replace $1/x$ on the right of~\eqref{eq:rowtest} by its tangent
$2/\rho-x/\rho^2$, making the test stronger. It now suffices to check both
endpoints by concavity of the difference. This includes $l=0$ without
division by zero. For pairs of intervals with left endpoints $l,l'$,
test $f=-1$ only when $l+l'\le w_*$. The case $f=0$ is automatic.
For positive $f$ test all integers through $\min(m_i,m_k)-v$.
We can skip a value if~\eqref{eq:positive} fails even at the left
endpoints, or if in a special row $(f-6)l'>9r_*(l)$, and likewise
with the two rows interchanged. These exclusions use nonincreasing upper bounds. If either size is in the last class, the positive tests are
automatic.

\begin{proof}[Completion of the proof of Proposition~\ref{prop:trace}]
The program \texttt{trace.py} verifies the coverage, the row and pair
inequalities, and the following strict lower bounds on
\[
 AL_0-B(jP_*-uY_*)-CD_*+\eta\bigl(10+120(1-t_1)\bigr).
\]
\begin{center}
\begin{tabular}{@{}lrrrr@{}}
\toprule
Application & Boxes & Row types & Pair tests & Lower bound\\
\midrule
116, auxiliary & 76 & 3,342 & 622,425 & $>72.076$\\
116, main      & 7 & 252 & 29,399 & $>72.269$\\
101, main      & 22 & 1,674 & 423,328 & $>64.069$\\
\bottomrule
\end{tabular}
\end{center}
Since $Y\ge L_0$, the first line contradicts~\eqref{eq:conclusion}
under failure of~\eqref{eq:aux116}. The other two lines now contradict
the same inequality with $j=72$ and $j=64$, respectively.
\end{proof}

For example, the first 101-voter box has $89.25\le W\le89.75$,
$A=0.9636325505$, $B=0.7085432323$ and $C=0.2872952104$.
The corresponding lower bound exceeds $64.26$.
For fixed $z_i$ the search for the remaining coefficients is a linear
program. We varied the $z_i$ numerically and rounded the coefficients
to multiples of $10^{-10}$. Only the rational certificates enter
the proof. Verification requires no optimization software.

\section{Verification and remaining questions}
The ancillary files contain Python 3 scripts that use integer arithmetic
and rational fractions for every proof test. Running
\texttt{python3 -B run\_all.py} from their directory checks the following
calculations and compares the output with the saved transcripts.
\begin{center}
\small
\begin{tabular}{@{}lp{.58\linewidth}@{}}
\toprule
File & Calculation \\
\midrule
\texttt{verify.py} & Product bound, greedy choices and slope tests\\
\texttt{thirtyone.py} & All intervals for the two-choice bound\\
\texttt{even.py} & Size-31 mass bounds and both quadratics\\
\texttt{atom\_99\_103\_118.py} & Largest-mass tests over nine intervals\\
\texttt{deficit84.py} & Three polynomial identities at 84 voters\\
\texttt{rank.py} & Diagonal dominance estimates at 95 voters\\
\texttt{trace.py} & Trace certificates for 101 and 116 voters\\
\texttt{barrier\_check.py} & Conditional distributions in Appendix~\ref{sec:barrier}\\
\bottomrule
\end{tabular}
\end{center}
The first odd size left open is 105 voters. At even sizes the first gaps
are 86 for strict winning and 120 for weak winning. One way forward is
to retain more of the original rankings. Lemma~\ref{lem:limit} keeps
only which voters rank each candidate below their pivot. It loses the
requirement that for each committee the opposing voters must agree on a
single outsider, who may vary with the committee. For arbitrary weights,
the next question is whether four candidates suffice with 32 distinct
rankings.

\paragraph{Use of AI.}
AI assistants were used to explore proof strategies, develop and check
mathematical arguments, write and test verification code, search the
literature, and draft and revise the manuscript. This work included the
second compression for 80 and 82 voters, the mass deficit argument for
84 voters, and the trace argument and certificates for 101 and 116 voters.

\appendix
\section{What information is lost at a cut?}\label{sec:barrier}
Put $c=4^{-1/3}$, $g=c-c^4=3c/4$ and $\beta=1-g\approx0.527530$.
The next two observations concern specified relaxations. Neither gives
an election with opposition above one half.

\subsection{The estimate using only low sets}
At a fixed $t$, sampling four times independently shows that some
committee satisfies $W(S)\le t^4$. This estimate is asymptotically
sharp for the low sets, even if all three inequalities in
Lemma~\ref{lem:cut} are imposed. To see this, take $d$ candidates,
uniform lottery mass and all $d!$ rankings with equal weight. Let
the pivot be the candidate immediately above the bottom
$k=\lfloor td\rfloor$ positions. The low mass and the probability of
being low are both $k/d$, and the probability of being above the
pivot is $(d-k-1)/d\le1-t$. For every quartet
\[
 W(S)=\frac{\binom{k}{4}}{\binom{d}{4}}\longrightarrow t^4 .
\]
The convergence is uniform in $t$. Sampling with and without replacement
differs by at most the probability of a repeat, at most $6/d$, and
$|t^4-(k/d)^4|\le4/d$. Thus optimizing $t$ for these pivots and this lottery
gives $\min_t(1-t+t^4)=\beta$ in the limit for the right side
of~\eqref{eq:cut-bound}. Yet the actual opposition to each quartet
is just $1/5$, by symmetry among the quartet and its challenger.

\subsection{A test with shared inputs}
One may try to remember how a candidate ranks on one ballot when
some inputs are reused. We specify a test in which the output may
be coupled to the inputs separately for each experiment.

Take $r\in\{1,2,3\}$ independent uniform ranks on $[0,1]$,
called anchors, and let $A$ denote their indexed list. Larger ranks
are better. Each of the $L=4-r$ other inputs uses a prescribed subset
$B$ of the anchor positions, possibly empty. Conditional on $A$, these
inputs are independent, with laws $K_B$ depending only on the indicated
ranks. The output must have law $K_A$ conditional on $A$ and wins
if it exceeds all four inputs. The kernels must be symmetric, with
$K_\varnothing$ uniform. Integrating out any anchor against uniform
measure must recover the kernel on the remaining positions.
The same kernels are used for all tests. The coupling of the output
with the inputs may depend on the test and on $A$.

\begin{proposition}\label{prop:barrier}
The supremum, over consistent kernels and allowed couplings, of the
minimum strict win probability over these tests equals $\beta$.
\end{proposition}
\begin{proof}
When each extra input is fresh, the four inputs are independent uniforms.
Consistency makes the output uniform. Success requires either output
above $c$ or all four inputs at most $c$, giving the bound $1-c+c^4$.

For the reverse inequality start from four independent uniforms with
maximum $M'$. Copy $M'$ with probability $\min\{1,1/(4(M')^3)\}$,
interpreted as one at zero. Otherwise draw independently with CDF
\[
 R(t)=(t-t^4)/g\quad(0\le t\le c),\qquad R(t)=1\quad(c<t\le1).
\]
The copied part has density $\min(4t^3,1)$ and total mass $1-g$.
The remaining part fills the density to one. Conditional on the $r$
anchors, denote the resulting CDF by $G_A$, set $a=\max A$ and
$v=\max(a,c)$. The conditional probability of rejecting the copy is
\[
 D_A=1-\frac{v^L}{4v^3}-\int_v^1\frac L4 s^{-r}\,ds .
\]
Indeed, below $c$ a copy is automatic, while for $a>c$ the maximum has
an atom of mass $a^L$ at $a$. The derivative of the expression for
$D_A$ with respect to $v$ is $(3/4)v^{-r}>0$.
Write $d_r$ for its value at $v=c$. Then $\E D_A=g$, and
\[
 G_A(t)=
 \begin{cases}
 D_A R(t),& t<a,\\
 t^L+d_rR(t),&a\le t\le c,\\
 1-\int_t^1 (L/4)s^{-r}\,ds,&t\ge\max(a,c).
 \end{cases}
\]
In particular $G_A(t)\le D_A+t^L$. These kernels are symmetric
and consistent by construction.

Let $b_L=\max_{0\le u\le1}(u-u^L)$, so
$b_1=0$, $b_2=1/4$ and $b_3=2/\sqrt{27}$.
For every nonempty subset $B$ of the anchor positions we claim
\begin{equation}\label{eq:rows}
 G_A(t)-G_B(t)\le D_A-b_L.
\end{equation}
Direct integration gives
$d_1=3/4-(\log 2)/2$, $d_2=3/2-3c^2$ and $d_3=9/8-3c/2$.
They lie in $(0.403,0.404)$, $(0.309,0.310)$ and $(0.180,0.181)$,
respectively. In particular $d_r>b_L$. This proves the claim for
$B=A$. For a proper nonempty subset, put $j=|B|$. We check three regions.

\emph{Below the highest anchor ($t<a$).}
Only a rejection contributes to $G_A(t)$, whereas $G_B(t)\ge D_B R(t)$.
The difference is at most $(D_A-D_B)R(t)\le\max(0,D_A-D_B)$.
This suffices since both $D_A$ and $D_B$ are at least $b_L$.

\emph{Between the highest anchor and the cut ($a\le t\le c$).}
The difference is
$t^{4-r}-t^{4-j}+(d_r-d_j)R(t)$. The script
\texttt{barrier\_check.py} bounds this above by $0.055$ for $(r,j)=(2,1)$
and by $0.171$ for $(3,1)$ and $(3,2)$, always below $d_r-b_L$.
Specifically, cover $[0,c]$ by 1,260 intervals $[x,y]$ of length $1/2000$
up to $0.63$. Use $y^{4-r}-x^{4-j}$ for the first difference and
$\max(0,x-y^4)/(3\cdot0.62997/4)$ as a lower bound for $R(t)$,
whose coefficient is negative. The bounds on $c$ follow by cubing,
and the logarithms use the first 12 terms of the series for
$2\operatorname{arctanh}((x-1)/(x+1))$ with a geometric tail bound.

\emph{Above both thresholds ($t\ge\max(a,c)$).}
Here $G_B(t)\ge t$. Indeed, the function
$1-t-\int_t^1((4-j)/4)s^{-j}\,ds$ is concave on $[c,1]$,
vanishes at 1 and has value $c^{4-j}+d_j-c>0$ at $c$.
This proves~\eqref{eq:rows} for $r=3$ using $G_A(t)\le D_A+t$.
For $(r,j)=(2,1)$ the difference is
$(3/4)\log(1/t)-(1/2)(1/t-1)$, maximized at $2/3$ and below $0.055$.

To ensure strict wins, add independent uniform noise on $[0,\delta]$
modulo one to the original output, where $0<\delta<1$.
Let $K_A$ be the resulting law with continuous CDF $F_A$ and let $e_A$
be the conditional probability of wrapping around. Uniformity and
consistency persist, with $\E e_A=\delta/2$.
Average the bounds above at $t$ minus the noise, taking CDFs to be
zero at negative arguments. A wrap adds at most $e_A$ to the first row.
This gives $F_A(t)\le D_A+e_A$ for $t<a$, and everywhere
\[
 F_A(t)\le D_A+e_A+t^L,\qquad
 F_A(t)\le F_B(t)+D_A+e_A-b_L\quad(B\ne\varnothing).
\]
The conditional CDF $H$ of the input maximum is zero below $a$ and
the product of the $L$ input CDFs at or above $a$. Let $u$ be their
smallest value at $t\ge a$. If a fresh draw attains it, then $u=t$.
Otherwise $F_A(t)\le u+D_A+e_A-b_L\le u^L+D_A+e_A$.
In both cases $F_A(t)\le H(t)+D_A+e_A$.

Given the input maximum $m$, draw its randomized quantile $U$ uniformly
between $H(m-)$ and $H(m)$, using their common value when equal.
Conditional on $A$, $U$ is uniform on $[0,1]$. Put $s=D_A+e_A+\delta$.
For $s<1$ couple the output to the quantile $(U+s)\bmod 1$ of $F_A$.
On $U<1-s$, continuity gives
$F_A(m)\le H(m-)+D_A+e_A<U+s$, so the output strictly exceeds $m$.
When $s\ge1$ use any coupling. Averaging gives success probability
at least $1-g-3\delta/2$. Let $\delta$ decrease to zero.
\end{proof}

The coupling here may change when the same inputs occur in different
experiments. In an election, all ballots must refer to the same outsider
for each committee. A proof using these additional constraints lies
outside the scope of Proposition~\ref{prop:barrier}.

\end{document}